# The Brightness of Starlink Version 3 Satellites

Anthony Mallama[1], Richard E. Cole[1], Robert H. McNaught and Scott Harrington

[1] IAU Centre for the Protection of the Dark and Quiet Sky

2026 December 9

Contact: anthony.mallama@gmail.com

Abstract

The mean of apparent magnitudes for Starlink Version 3 satellites observed above 30 degrees elevation is 5.11 +/- 0.03. All of those magnitudes are brighter than the IAU recommended limits for protection of astronomical research activities and for aesthetic appreciation of the night sky. The mean of all 118 magnitudes adjusted to a uniform distance of 1,000 km is 6.42 +/- 0.05. SpaceX greatly reduced the brightness of Starlink V2 spacecraft compared to V1. However, V3 spacecraft are brighter than V2 by approximately the ratio of their surface areas.

## 1. Introduction

Bright satellites are an issue for professional astronomers (Barentine et al. 2023) and amateurs (Mallama and Young, 2021) because they interfere with celestial observations. This concern has worsened with the growing number of spacecraft constellations in recent years.

Mallama and Cole (2025) reported magnitude statistics for all the major satellite constellations. That information is frequently updated on our website.

Most recently SpaceX launched the first batch of Version 3 (V3) Starlink satellites aboard their Starship. This paper reports on 118 visible wavelength magnitudes of those spacecraft.

Section 2 describes the spacecraft and their orbits. Section 3 discusses the methods of photometric measurement. Section 4 characterizes the brightness of V3 satellites. Section 5 addresses the impact of Starlink satellites on astronomy as well as brightness mitigation. Section 6 summarizes our conclusions.

## 2. The satellites and their orbits

The V3 spacecraft are larger than V1.5 and V2 as shown in Figure 1. The surface area for V3 is approximately 274 $m^2$. (Note: the V2 spacecraft have also been previously designated by SpaceX as V2-mini or Gen2-mini – here we refer to them as V2 and the larger version launched solely by Starship as V3.)

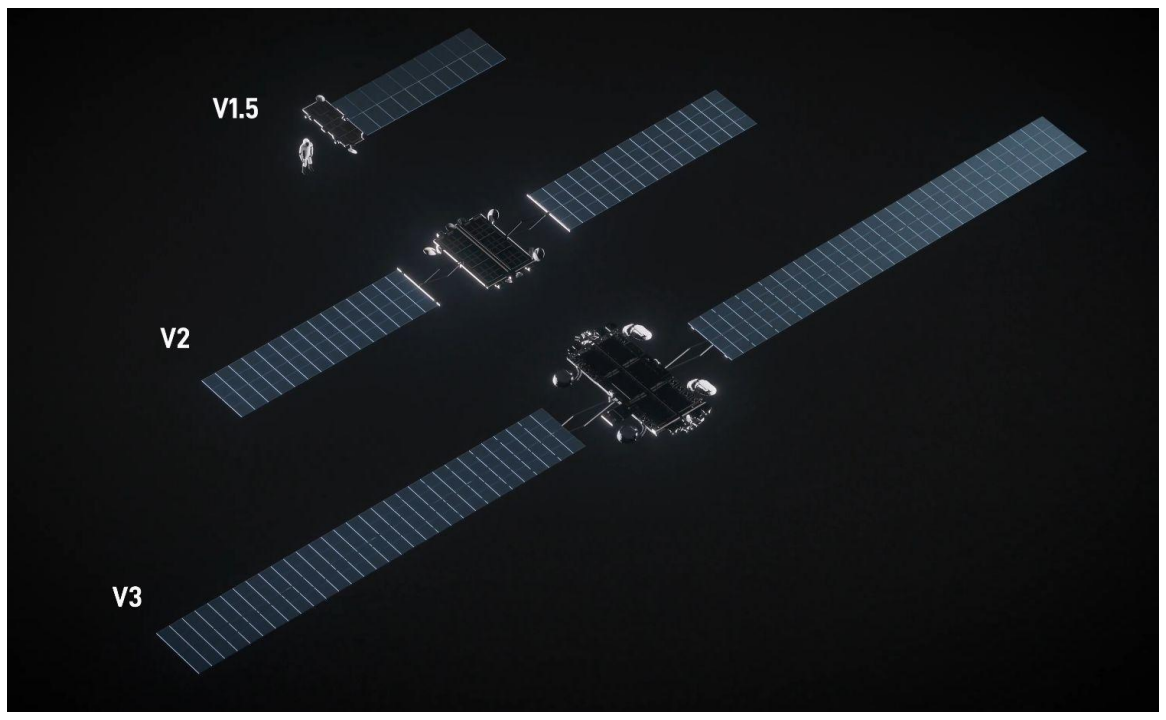

*Figure 1. Size comparison for versions 1.5, 2 and 3. The principal components that reflect sunlight are the flat chassis and the solar arrays. Credit: SpaceX*

The first group of 26 V3 Starlink satellites was launched into $30.5^o$ inclination orbits on 2026 September 28. They ascended from 270 km altitude to 345 km as shown in Figure 2.

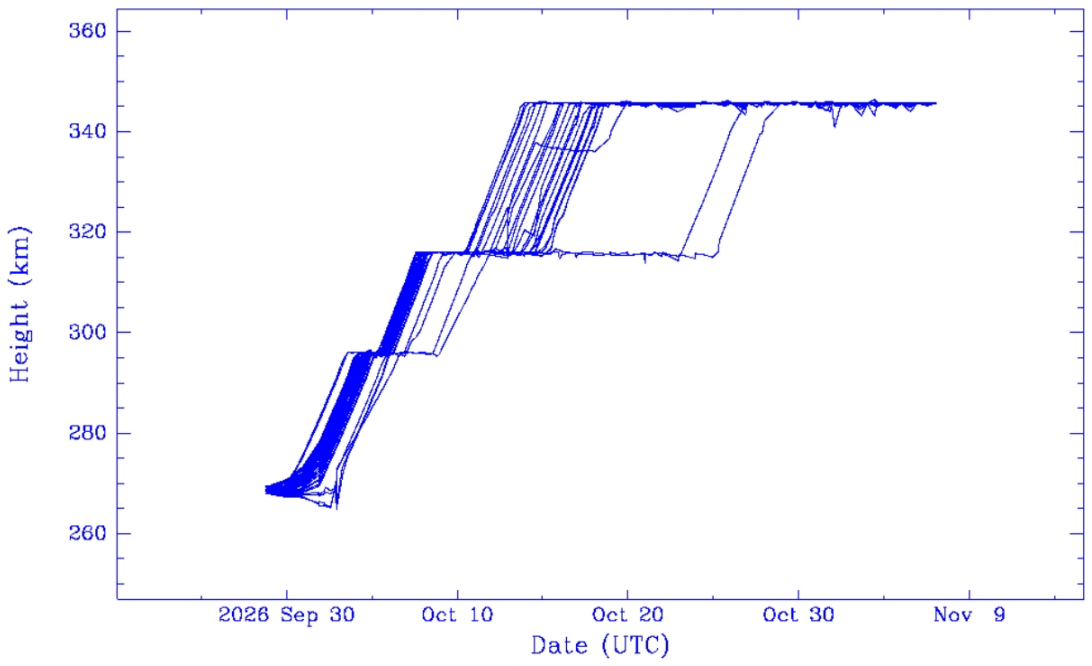

*Figure 2. Ascent of V3 satellites. (Credit: J. McDowell, planet4589.org)*

## 3. Observational methods

The magnitudes analyzed in this study were obtained from video recordings and by eye. The video observations were obtained with a Canon 6D MkII camera. The Bayer filter combines red, green, and blue light producing magnitudes that are similar to the Johnson V-band. The system used a 85mm f/1.2 lens and was operated at ISO 25600. Reference star magnitudes were obtained from the Guide 9 catalog. McNaught determined 99 video magnitudes from $32^o$ south latitude. The estimated accuracy of a single measurement is 0.4 magnitude.

The magnitudes recorded visually were determined by comparing satellite brightness to nearby reference stars. Proximity between the spacecraft and those stars accounts for variations in sky transparency and sky brightness. This method of observing is described more thoroughly by Mallama (2022). Harrington recorded 19 visual magnitudes from $36^o$ north latitude. The estimated accuracy of a single measurement is 0.2 magnitude.

The Starlink V3 satellites discussed in this paper are in $30^o$ inclination orbits. Meanwhile, the observers are located at latitudes $36^o$ north and $32^o$ south. Therefore, the spacecraft never passed directly through zenith and most observations were recorded at low to middle elevations above the horizon. This geometry can introduce an observational selection bias. So, we distinguish those observations recorded above $30^o$ elevation in the analysis that follows.

SpaceX kindly verified that all our observations were recorded when the satellites were in brightness mitigation mode. Additionally, all the observations were taken when the satellites were at their operational heights.

## 4. Brightness characterization

Apparent magnitude is the parameter that impacts astronomy most directly. The 118 measures described above are plotted as a function of satellite elevation above the horizon in Figure 3. The mean (M), standard deviation (SD) and standard deviation of the mean (SDM) for all magnitudes are 5.44, 0.60 and 0.06, respectively. Those at higher elevations are generally brighter because the spacecraft are nearer to the observer. For observations above 30º, M, SD and SDM are 5.11, 0.27 and 0.03. We take these to be the characteristic values because most astronomical observations occur above that elevation.

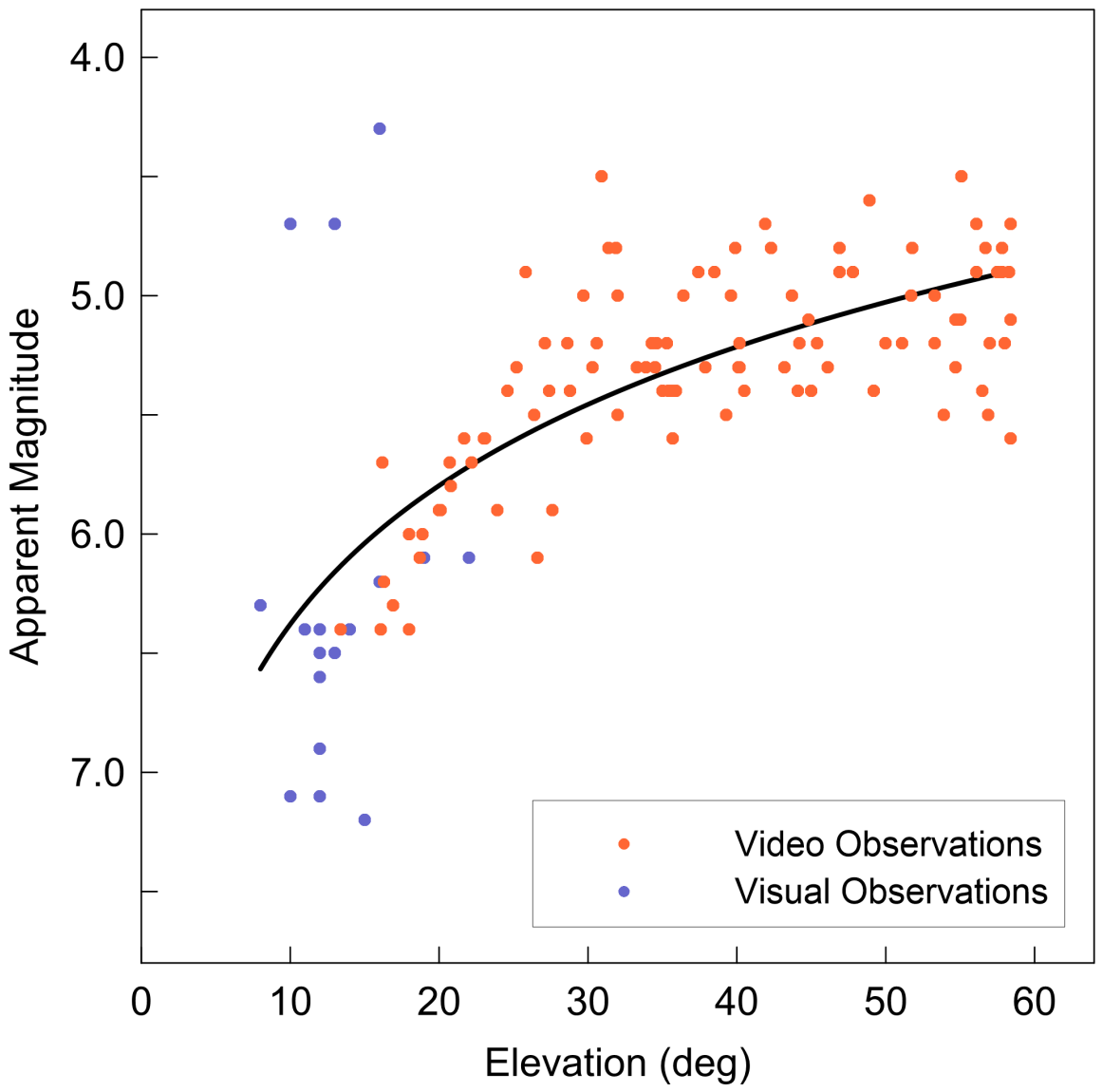

*Figure 3. Satellite brightness increases with elevation above the horizon. Values of the best fitting log function evaluated at 30º and 58º elevation are magnitudes 5.46 and 4.90, respectively. Sixty-nine of the observations were recorded above elevation 30º.*

Apparent magnitudes may be adjusted to a standard distance of 1,000 km to remove the effect of range. For these 1000-km magnitudes M, SD and SDM are 6.42, 0.52 and 0.05, respectively. Our most current and robust 1000-km mean magnitude for V2 internet satellites is 7.35 as reported on our website. So, the V3 spacecraft are brighter by 0.93 magnitudes or a factor of 2.4. The ratio of surface areas between V3 and V2 is also approximately 2.4 (see Figure 4). Thus, the brightness increase may be attributed to the size difference.

Another important parameter of brightness characterization, called the phase angle, is that arc measured at a satellite between the directions to the Sun and to the observer. Phase angle analysis employs 1000-km magnitudes so that distance is not a factor. Satellites are usually bright at small phase angles because they are nearly fully lit by the Sun. Spacecraft with flat chassis may also be bright at large phase angles due to forward reflection of sunlight or earthlight from the Earth-facing side. The geometry of the Sun, spacecraft and observer requires that satellites are relatively near the horizon at small and large phase angles.

| | Length (m) | Width (m) | Number | Area ($m^2$) |
| --- | --- | --- | --- | --- |
| Solar Array F9-1 | 8.1 | 2.8 | 1 | 22.68 |
| Bus F9-1 | 2.8 | 1.3 | 1 | 3.64 |
| Total Area F9-1 | | | | 26.32 |
| | | | | |
| Solar Array F9-2 | 12.8 | 4.1 | 2 | 104.96 |
| Bus F9-2 | 4.1 | 2.7 | 1 | 11.07 |
| Total Area F9-2 | | | | 116.03 |
| | | | | |
| Solar Array Starship | 20.2 | 6.36 | 2 | 256.94 |
| Bus Starship | 6.4 | 2.7 | 1 | 17.28 |
| Total Area Starship | | | | 274.22 |

*Figure 4. Table of surface areas. Credit: SpaceX.*

The phase function for Starlink V3 is illustrated in Figure 5. Brightness is greater at small and large phase angles than at those near 90º.

Enhanced brightness at low phase angles is not especially significant for astronomical observations as many of them are scheduled when celestial objects are near their culmination in the sky. However, enhanced brightness at high phase angles may impact some specialized astronomical studies, such as comet and asteroid surveys, which can occur at those angles.

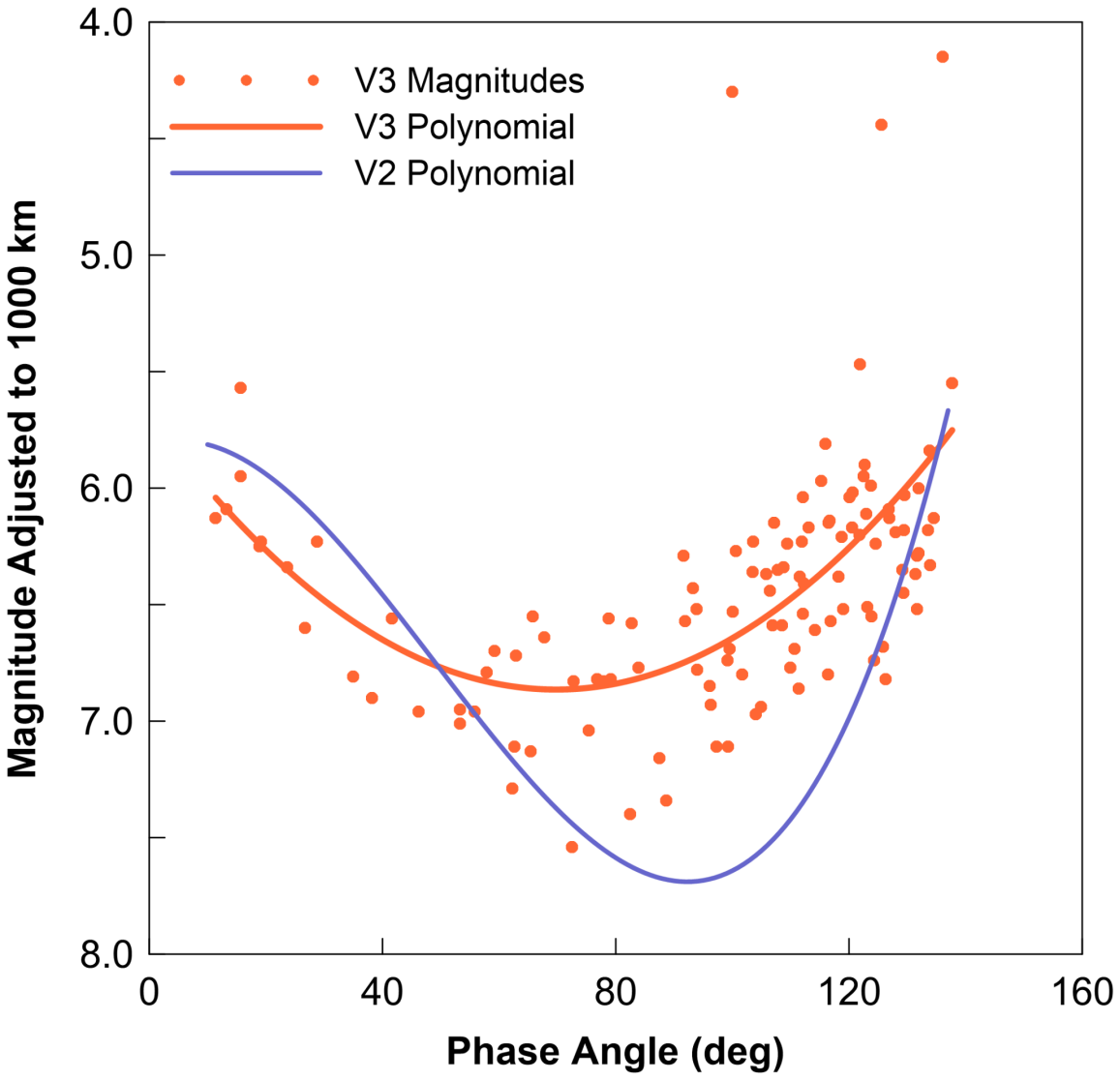

*Figure 5. Phase functions for Starlink V3 and V2. Polynomial coefficients 0 through 2 for V3 are 5.68, 0.0336 and -2.41E-4.*

## 5. Astronomy and brightness mitigation

The International Astronomical Union defined upper limits to spacecraft brightness that minimize interference with observational research (IAU, 2024). For satellite altitudes up to 550 km that limit is Johnson V magnitude 7.0. The IAU statement also recommends that satellites should not be visible to the unaided eye for aesthetic reasons. Objects of magnitude 6.0 can be seen at locations where the sky is minimally affected by light pollution.

SpaceX has attempted to bring their Starlink satellites into compliance with the IAU recommendation. The company applies a surface layer to the chassis which reflects sunlight away from observers on the ground. They also orient the solar arrays to minimize brightness. Nevertheless, all the magnitudes for Starlink V3 satellites recorded above $30^o$ elevation exceed both the research and aesthetic IAU limits.

The mean 1000-km magnitudes for Starlink V1.0 and V2 satellites are 5.89 and 7.35, respectively, as reported on our website. So, V2 spacecraft are more than three times fainter than V1 despite being four times as large. Meanwhile, we find that 1000-km magnitudes for V3 spacecraft average 2.4 times the brightness of V2. That change is approximately proportional to the increased surface area which suggests that additional gains in brightness mitigation beyond those of V2 are more difficult to achieve.

However, SpaceX informed us that they are improving surface coatings for several components of their spacecraft. So, some additional gains are still expected in future V3 satellites.

Finally, the low 345 km height of V3 spacecraft helps to reduce their interference with astronomical observing. At that altitude a satellite near zenith is only sunlit while the Sun is less than about $18^o$ below the horizon, it crosses the field approximately 1.6 times faster than at 550 km, and it is more out of focus in large telescopes.

## 6. Conclusions

This study reports photometry of Starlink V3 satellites. The mean of apparent magnitudes above $30^o$ elevation is 5.11 +/- 0.03. All of those magnitudes exceed the IAU recommended brightness limits for protection of astronomical research and aesthetic appreciation of the night sky. The mean of all magnitudes adjusted to a uniform distance of 1,000 km is 6.42 +/- 0.05. SpaceX made significant progress in brightness mitigation between V1 and V2. However, V3 spacecraft are brighter than V2 by approximately the ratio of surface areas.

## Data availability

All observations are listed in the appendix to this paper.

## Acknowledgements

The authors thank the IAU CPS for facilitating collegial review of this work and the reviewers for their constructive comments. The comments were provided in an advisory capacity and do not imply endorsement of this publication by the CPS.

The views expressed in this publication are those of the authors and do not necessarily represent the views of the International Astronomical Union, the IAU CPS, or its Partner Organisations.

# Appendix - Observations

Sat_El and Sat_Az are the satellite elevation and azimuth.
Sol_El and Sol_Az are the solar elevation and azimuth.
Spacecraft height is in kilometers.

| Observer | NORAD | UTC_Date | UTC_Time | Sat_El | Sat_Az | Mag. | Height | Sol_El | Sol_Az |
|---|---|---|---|---|---|---|---|---|---|
| Harrington | 100866 | 2026-10-18 | 0:28:55 | 16 | 229 | 5.9 | 345 | -13 | 267 |
| Harrington | 100866 | 2026-10-18 | 0:29:20 | 19 | 219 | 6.1 | 345 | -13 | 267 |
| Harrington | 100866 | 2026-10-18 | 0:30:55 | 22 | 170 | 6.1 | 345 | -13 | 267 |
| Harrington | 100880 | 2026-10-18 | 0:51:00 | 16 | 223 | 6.2 | 345 | -18 | 271 |
| Harrington | 100880 | 2026-10-18 | 0:51:33 | 19 | 209 | 6.1 | 345 | -18 | 271 |
| Harrington | 100876 | 2026-10-19 | 0:45:00 | 10 | 235 | 4.7 | 345 | -17 | 270 |
| Harrington | 100876 | 2026-10-19 | 0:45:40 | 13 | 224 | 4.7 | 345 | -17 | 270 |
| Harrington | 100876 | 2026-10-19 | 0:46:50 | 16 | 196 | 4.3 | 345 | -17 | 270 |
| Harrington | 100875 | 2026-10-19 | 0:55:30 | 8 | 238 | 6.3 | 345 | -19 | 271 |
| Harrington | 100875 | 2026-10-19 | 0:56:35 | 12 | 224 | 7.1 | 345 | -19 | 271 |
| Harrington | 100877 | 2026-10-19 | 1:00:55 | 12 | 226 | 6.6 | 345 | -20 | 272 |
| Harrington | 100877 | 2026-10-19 | 1:01:35 | 14 | 212 | 6.4 | 345 | -20 | 272 |
| Harrington | 100877 | 2026-10-19 | 1:02:10 | 15 | 198 | 7.2 | 345 | -20 | 272 |
| Harrington | 100878 | 2026-10-19 | 1:07:50 | 12 | 218 | 6.5 | 345 | -21 | 273 |
| Harrington | 100878 | 2026-10-19 | 1:08:15 | 13 | 210 | 6.5 | 345 | -21 | 273 |
| Harrington | 100879 | 2026-10-19 | 1:11:35 | 11 | 225 | 6.4 | 345 | -22 | 273 |
| Harrington | 100879 | 2026-10-19 | 1:12:10 | 12 | 213 | 6.4 | 345 | -22 | 273 |
| Harrington | 100880 | 2026-10-19 | 1:13:45 | 10 | 227 | 7.1 | 345 | -22 | 274 |
| Harrington | 100880 | 2026-10-19 | 1:14:25 | 12 | 214 | 6.9 | 345 | -22 | 274 |
| McNaught | 100861 | 2026-10-19 | 17:44:29 | 36.4 | 60.4 | 5 | 352.5 | -19 | 116.2 |
| McNaught | 100861 | 2026-10-19 | 17:44:34 | 34.5 | 62.9 | 5.3 | 352.5 | -19 | 116.1 |
| McNaught | 100874 | 2026-10-19 | 17:48:36 | 43.7 | 50 | 5 | 352.4 | -18.3 | 115.5 |
| McNaught | 100874 | 2026-10-19 | 17:48:44 | 40.2 | 55.9 | 5.3 | 352.4 | -18.2 | 115.5 |
| McNaught | 100874 | 2026-10-19 | 17:48:58 | 34.6 | 63.5 | 5.2 | 352.4 | -18.2 | 115.4 |
| McNaught | 100874 | 2026-10-19 | 17:49:23 | 26.4 | 72 | 5.5 | 352.5 | -18.1 | 115.4 |
| McNaught | 100874 | 2026-10-19 | 17:49:55 | 18.9 | 78 | 6 | 352.5 | -18 | 115.3 |
| McNaught | 100874 | 2026-10-19 | 17:50:11 | 16.1 | 80 | 6.4 | 352.5 | -18 | 115.2 |
| McNaught | 100874 | 2026-10-19 | 17:50:29 | 13.4 | 81.7 | 6.4 | 352.5 | -17.9 | 115.2 |
| McNaught | 100856 | 2026-10-19 | 17:54:49 | 53.3 | 25.2 | 5 | 352.5 | -17.1 | 114.5 |
| McNaught | 100856 | 2026-10-19 | 17:55:09 | 45.4 | 48.8 | 5.2 | 352.6 | -17 | 114.4 |
| McNaught | 100856 | 2026-10-19 | 17:55:20 | 40.5 | 57.1 | 5.4 | 352.6 | -17 | 114.4 |
| McNaught | 100863 | 2026-10-19 | 17:59:19 | 51.7 | 34.7 | 5 | 352.4 | -16.2 | 113.8 |
| McNaught | 100863 | 2026-10-19 | 17:59:30 | 46.9 | 47 | 4.8 | 352.5 | -16.2 | 113.7 |
| McNaught | 100863 | 2026-10-19 | 17:59:40 | 42.3 | 55.1 | 4.8 | 352.5 | -16.1 | 113.7 |
| McNaught | 100863 | 2026-10-19 | 17:59:50 | 37.9 | 61.1 | 5.3 | 352.5 | -16.1 | 113.7 |
| McNaught | 100863 | 2026-10-19 | 18:00:00 | 33.9 | 65.6 | 5.3 | 352.5 | -16.1 | 113.6 |
| McNaught | 100863 | 2026-10-19 | 18:00:09 | 30.6 | 68.8 | 5.2 | 352.5 | -16 | 113.6 |
| McNaught | 100863 | 2026-10-19 | 18:00:19 | 27.4 | 71.6 | 5.4 | 352.5 | -16 | 113.6 |
| McNaught | 100863 | 2026-10-19 | 18:00:29 | 24.6 | 73.8 | 5.4 | 352.5 | -16 | 113.6 |
| McNaught | 100863 | 2026-10-19 | 18:00:39 | 22.2 | 75.7 | 5.7 | 352.5 | -15.9 | 113.5 |
| McNaught | 100863 | 2026-10-19 | 18:00:49 | 20 | 77.2 | 5.9 | 352.5 | -15.9 | 113.5 |
| McNaught | 100863 | 2026-10-19 | 18:00:59 | 18 | 78.5 | 6.4 | 352.5 | -15.9 | 113.5 |
| McNaught | 100863 | 2026-10-19 | 18:01:09 | 16.3 | 79.6 | 6.2 | 352.5 | -15.8 | 113.5 |
| McNaught | 100870 | 2026-10-19 | 18:03:19 | 55.1 | 2.7 | 4.5 | 322.9 | -15.4 | 113.1 |
| McNaught | 100870 | 2026-10-19 | 18:03:50 | 44.8 | 48.2 | 5.1 | 322.9 | -15.3 | 113 |
| McNaught | 100870 | 2026-10-19 | 18:04:00 | 39.9 | 56 | 4.8 | 322.9 | -15.3 | 113 |
| McNaught | 100870 | 2026-10-19 | 18:04:10 | 35.4 | 61.8 | 5.4 | 322.9 | -15.3 | 113 |
| McNaught | 100870 | 2026-10-19 | 18:04:20 | 31.4 | 66.1 | 4.8 | 322.9 | -15.2 | 113 |
| McNaught | 100870 | 2026-10-19 | 18:04:39 | 25.2 | 71.7 | 5.3 | 322.9 | -15.2 | 112.9 |
| McNaught | 100870 | 2026-10-19 | 18:04:59 | 20.1 | 75.6 | 5.9 | 322.9 | -15.1 | 112.9 |
| McNaught | 100870 | 2026-10-19 | 18:05:09 | 18 | 77.1 | 6 | 322.9 | -15.1 | 112.8 |
| McNaught | 100870 | 2026-10-19 | 18:05:19 | 16.2 | 78.3 | 5.7 | 322.9 | -15 | 112.8 |
| McNaught | 100855 | 2026-10-19 | 18:03:19 | 56.5 | 355.9 | 5.4 | 352.5 | -15.4 | 113.1 |
| McNaught | 100855 | 2026-10-19 | 18:03:50 | 48.9 | 43.9 | 4.6 | 352.5 | -15.3 | 113 |
| McNaught | 100855 | 2026-10-19 | 18:04:00 | 44.2 | 52.9 | 5.2 | 352.5 | -15.3 | 113 |
| McNaught | 100855 | 2026-10-19 | 18:04:10 | 39.6 | 59.4 | 5 | 352.5 | -15.3 | 113 |
| McNaught | 100855 | 2026-10-19 | 18:04:20 | 35.3 | 64.3 | 5.2 | 352.5 | -15.2 | 113 |
| McNaught | 100855 | 2026-10-19 | 18:04:29 | 31.9 | 67.7 | 4.8 | 352.5 | -15.2 | 112.9 |
| McNaught | 100855 | 2026-10-19 | 18:04:39 | 28.6 | 70.7 | 5.2 | 352.5 | -15.2 | 112.9 |
| McNaught | 100855 | 2026-10-19 | 18:04:59 | 23 | 75 | 5.6 | 352.5 | -15.1 | 112.9 |
| McNaught | 100855 | 2026-10-19 | 18:05:09 | 20.7 | 76.6 | 5.7 | 352.5 | -15.1 | 112.8 |
| McNaught | 100855 | 2026-10-19 | 18:05:19 | 18.7 | 77.9 | 6.1 | 352.5 | -15 | 112.8 |
| McNaught | 100855 | 2026-10-19 | 18:05:29 | 16.9 | 79.1 | 6.3 | 352.5 | -15 | 112.8 |
| McNaught | 100866 | 2026-10-19 | 18:17:20 | 40.2 | 59 | 5.2 | 352.6 | -12.7 | 111 |
| McNaught | 100866 | 2026-10-19 | 18:17:30 | 35.9 | 63.8 | 5.4 | 352.6 | -12.6 | 110.9 |
| McNaught | 100866 | 2026-10-19 | 18:17:40 | 32 | 67.4 | 5.5 | 352.6 | -12.6 | 110.9 |
| McNaught | 100875 | 2026-10-19 | 18:20:22 | 46.1 | 311.1 | 5.3 | 352.6 | -12.1 | 110.5 |
| McNaught | 100875 | 2026-10-19 | 18:20:32 | 51.1 | 320.8 | 5.2 | 352.6 | -12 | 110.5 |
| McNaught | 100875 | 2026-10-19 | 18:20:40 | 54.7 | 331.2 | 5.1 | 352.6 | -12 | 110.5 |
| McNaught | 100875 | 2026-10-19 | 18:20:50 | 57.8 | 347.9 | 4.8 | 352.6 | -12 | 110.4 |
| McNaught | 100875 | 2026-10-19 | 18:21:00 | 58.3 | 7.1 | 4.9 | 352.6 | -12 | 110.4 |
| McNaught | 100875 | 2026-10-19 | 18:21:10 | 56.1 | 25.1 | 4.7 | 352.6 | -11.9 | 110.4 |
| McNaught | 100875 | 2026-10-19 | 18:21:20 | 51.8 | 39.2 | 4.8 | 352.6 | -11.9 | 110.4 |
| McNaught | 100875 | 2026-10-19 | 18:21:30 | 46.9 | 49.4 | 4.9 | 352.6 | -11.9 | 110.3 |
| McNaught | 100875 | 2026-10-19 | 18:21:40 | 41.9 | 56.7 | 4.7 | 352.6 | -11.8 | 110.3 |
| McNaught | 100875 | 2026-10-19 | 18:21:50 | 37.4 | 62 | 4.9 | 352.6 | -11.8 | 110.3 |
| McNaught | 100875 | 2026-10-19 | 18:22:00 | 33.3 | 65.9 | 5.3 | 352.6 | -11.8 | 110.3 |
| McNaught | 100875 | 2026-10-19 | 18:22:10 | 29.7 | 69 | 5 | 352.6 | -11.7 | 110.2 |
| McNaught | 100875 | 2026-10-19 | 18:22:20 | 26.6 | 71.4 | 6.1 | 352.6 | -11.7 | 110.2 |
| McNaught | 100875 | 2026-10-19 | 18:22:30 | 23.9 | 73.3 | 5.9 | 352.6 | -11.7 | 110.2 |
| McNaught | 100875 | 2026-10-19 | 18:22:39 | 21.7 | 74.8 | 5.6 | 352.6 | -11.6 | 110.2 |
| McNaught | 100879 | 2026-10-19 | 18:35:59 | 53.3 | 325 | 5.2 | 352.6 | -9 | 108.2 |
| McNaught | 100879 | 2026-10-19 | 18:36:09 | 57 | 340.4 | 5.2 | 352.6 | -8.9 | 108.2 |
| McNaught | 100879 | 2026-10-19 | 18:36:19 | 58.4 | 359.2 | 5.6 | 352.6 | -8.9 | 108.2 |
| McNaught | 100879 | 2026-10-19 | 18:36:29 | 56.9 | 18 | 5.5 | 352.6 | -8.9 | 108.1 |
| McNaught | 100877 | 2026-10-19 | 18:23:59 | 27.1 | 290.2 | 5.2 | 351.5 | -11.4 | 110 |
| McNaught | 100877 | 2026-10-19 | 18:24:09 | 30.3 | 292.7 | 5.3 | 351.5 | -11.3 | 109.9 |
| McNaught | 100877 | 2026-10-19 | 18:24:20 | 34.3 | 296.3 | 5.2 | 351.5 | -11.3 | 109.9 |
| McNaught | 100877 | 2026-10-19 | 18:24:30 | 38.5 | 300.5 | 4.9 | 351.5 | -11.3 | 109.9 |
| McNaught | 100877 | 2026-10-19 | 18:24:40 | 43.2 | 306.3 | 5.3 | 351.5 | -11.2 | 109.9 |
| McNaught | 100877 | 2026-10-19 | 18:24:49 | 47.8 | 313.3 | 4.9 | 351.6 | -11.2 | 109.8 |
| McNaught | 100877 | 2026-10-19 | 18:25:09 | 56.7 | 339.1 | 4.8 | 351.6 | -11.1 | 109.8 |
| McNaught | 100877 | 2026-10-19 | 18:25:29 | 57.5 | 16.8 | 4.9 | 351.6 | -11.1 | 109.7 |
| McNaught | 100877 | 2026-10-19 | 18:25:39 | 53.9 | 32.9 | 5.5 | 351.6 | -11 | 109.7 |
| McNaught | 100877 | 2026-10-19 | 18:25:49 | 49.2 | 44.8 | 5.4 | 351.6 | -11 | 109.7 |
| McNaught | 100877 | 2026-10-19 | 18:25:59 | 44.1 | 53.2 | 5.4 | 351.6 | -11 | 109.7 |
| McNaught | 100877 | 2026-10-19 | 18:26:09 | 39.3 | 59.3 | 5.5 | 351.6 | -10.9 | 109.6 |
| McNaught | 100877 | 2026-10-19 | 18:26:19 | 35 | 63.8 | 5.4 | 351.6 | -10.9 | 109.6 |
| McNaught | 100877 | 2026-10-19 | 18:26:27 | 32 | 66.6 | 5 | 351.6 | -10.9 | 109.6 |
| McNaught | 100877 | 2026-10-19 | 18:26:30 | 30.9 | 67.5 | 4.5 | 351.6 | -10.9 | 109.6 |
| McNaught | 100877 | 2026-10-19 | 18:26:33 | 29.9 | 68.4 | 5.6 | 351.6 | -10.9 | 109.6 |
| McNaught | 100877 | 2026-10-19 | 18:26:40 | 27.6 | 70.1 | 5.9 | 351.6 | -10.8 | 109.6 |
| McNaught | 100868 | 2026-10-19 | 18:27:19 | 56.1 | 336 | 4.9 | 351.4 | -10.7 | 109.5 |
| McNaught | 100868 | 2026-10-19 | 18:27:29 | 58.4 | 354.1 | 4.7 | 351.5 | -10.7 | 109.5 |
| McNaught | 100868 | 2026-10-19 | 18:27:39 | 57.8 | 13.5 | 4.9 | 351.5 | -10.6 | 109.4 |
| McNaught | 100868 | 2026-10-19 | 18:27:49 | 54.7 | 30.2 | 5.3 | 351.5 | -10.6 | 109.4 |
| McNaught | 100868 | 2026-10-19 | 18:27:59 | 50 | 42.8 | 5.2 | 351.5 | -10.6 | 109.4 |
| McNaught | 100868 | 2026-10-19 | 18:28:09 | 45 | 51.7 | 5.4 | 351.5 | -10.5 | 109.4 |
| McNaught | 100868 | 2026-10-19 | 18:28:19 | 40.1 | 58.1 | 5.3 | 351.5 | -10.5 | 109.3 |
| McNaught | 100868 | 2026-10-19 | 18:28:29 | 35.7 | 62.9 | 5.6 | 351.5 | -10.5 | 109.3 |
| McNaught | 100878 | 2026-10-19 | 18:30:09 | 20.8 | 285 | 5.8 | 352.6 | -10.1 | 109.1 |
| McNaught | 100878 | 2026-10-19 | 18:30:19 | 23.1 | 286.5 | 5.6 | 352.6 | -10.1 | 109 |
| McNaught | 100878 | 2026-10-19 | 18:30:29 | 25.8 | 288.4 | 4.9 | 352.7 | -10.1 | 109 |
| McNaught | 100878 | 2026-10-19 | 18:30:39 | 28.8 | 290.6 | 5.4 | 352.7 | -10 | 109 |
| McNaught | 100878 | 2026-10-19 | 18:30:58 | 35.7 | 296.7 | 5.4 | 352.7 | -10 | 108.9 |
| McNaught | 100878 | 2026-10-19 | 18:31:39 | 55 | 330.5 | 5.1 | 352.8 | -9.8 | 108.8 |
| McNaught | 100878 | 2026-10-19 | 18:31:49 | 58 | 347.5 | 5.2 | 352.8 | -9.8 | 108.8 |
| McNaught | 100878 | 2026-10-19 | 18:31:59 | 58.4 | 6.9 | 5.1 | 352.8 | -9.8 | 108.8 |